# The Power-Law of Topological Contraction and Emergent Shuttle Flow in a Slime molds Model of Self-Propelled Particles

Luolan Chen, Bingyang Han and Tieyan Si*

School of Physics, Harbin Institute of Technology, Harbin, 150001 China.

Email: tieyansi@hit.edu.cn

## Abstract

The unicellular *Physarum polycephalum*, usually termed as slime molds, can construct efficient transport networks among spatially distributed food sources, displaying an ability to solve optimized transportation problems. However, how such biological intelligence emerges from basic interactions remains unclear. Here, we develop an agent-based model in which the *Physarum* plasmodium is represented by interacting self-propelled particles. Static food sources provide large-scale chemotactic guidance, while chemoattractant deposited by moving particles reinforces efficient and frequently used paths. The simulated network evolution progressively eliminates redundant paths and contracts loops, approaching a near-optimal transport configuration. The network genus number and total length exhibit power-law relaxation rather than single-exponential decay. We introduced a nonlinear loop-elimination equation to describe the network relaxation dynamics, revealing a strong correlation among the topological contraction process of different loops. Within established veins, particle populations and mean velocities undergo periodic oscillations. A vectorial velocity order parameter reveals periodic reversals of particle motion and a strong correlation between local density and collective alignment, indicating the emergence of oscillatory shuttle flow qualitatively consistent with that observed in living *Physarum*. Our results demonstrate that adaptive network optimization, collective alignment, and oscillatory transport can emerge from particle-level dynamics without centralized control. This slime molds model provides a physical framework for reproducing *Physarum*-like network formation with active matter and designing decentralized network of swarming microrobots.

# 1. Introduction

Transport networks are ubiquitous in complex system ranging from neural network of biological system to railway transportation grids. Designing optimal transport networks is a fundamental problem that requires balancing multiple objectives, including transport efficiency, construction cost, and robustness against environmental perturbations[1–3]. These requirements are often conflicting, making the problem extremely challenging in large-scale systems[4]. Classical path optimization algorithms, such as Dijkstra's algorithm, cost increasingly huge computation resource as the network size grows[5]. Biological system have evolved successful transport architectures that achieve trade-offs between cost, coverage, and long-distance connectivity[6,7]. Many nature-inspired methods, including neural networks, genetic algorithms, ant colony optimization algorithms, and particle swarm optimization algorithms, have been developed to tackle large-scale optimization problems[8–12].

The slime molds exhibits the remarkable ability to construct highly efficient transportation networks among distributed food sources[13,14], which matches the optimal path, as shown in our experiment Fig. 1. How this biological intelligence emerges from the simple organism remains poorly understood. *Physarum polycephalum* is a unicellular, multinucleate organism that forms an extended, adaptive protoplasmic network. Within this network, the protoplasm fluid oscillates back and forth periodically every 1.5-3 minutes[15–17]. During its growth and adaptation, the slime molds network continuously reorganizes transportation channels through the progressive elimination of redundant veins and the reinforcement of frequently used veins, ultimately converging toward an efficient transport structure that is comparable with man-made railway networks with efficiency, cost and robustness[14].

The slime molds also exhibit a wide range of adaptive behaviors associated with collective intelligence, including solving maze [18], risk path selection [19], and the resolution of other geometrical puzzles[20]. In more complex cases, the slime molds is able to make irrational decision[21] , anticipate periodic events[22] and solve the two-armed bandit problem[23]. What makes the slime molds particularly fascinating is its nature as a decentralized system without central controller[24], where global functionality emerges from simple interactions among local components[6,25]. Theoretical understanding on this emergent intelligence were proposed from multiple perspectives, including fluid mechanics[26–28], mechanical and/or chemical interactions[29–32], and agent-based models[25,33], leading to applications in path finding[26], transportation network planning[14,34], and cosmic web reconstructing[35–37]. However, current models of slime molds networks are often not realizable in laboratory active-matter systems, and sometimes cannot even be faithfully reproduced by slime molds itself. For example, many existing models predict perfect Steiner nodes and pure treelike structures[33], which are characteristic of computational science rather than of real Slime molds networks. In contrast, loops are widely observed in biological transport networks, and play a key role in maintaining robustness[38].

Inspired by collective behaviors in active matter systems such as flocking birds, ant colonies, and synthetic swarms[39], we develop an agent-based model of Slime molds based on interacting motile units, which proposed a way to simulate Slime molds networks by swarming artificial microparticles in laboratory. In this model, the *Physarum* plasmodium is coarse-grained as a collection of self-propelled hard-core particles, which represents discrete mesoscopic units of the slime molds organism. Each particle secretes chemoattractant after successful movement, and responds to chemoattractant generated by food sources and other particles. The chemotaxis effect acts as positive feedback to glue particles along high-flux transport pathways, and cut off low-activity ones, thereby driving the emergence of efficient transport networks. The model is controlled by two key physical parameters: the diffusion coefficient of the chemoattractant and the sensing range of each particle, which together regulate the balance between spatial exploration and local reinforcement.

The paper is organized as follows. Section 2 presents experimental observations of a Slime molds network formed around four food sources and introduces an agent-based model based on many self-propelled particles. Section 3 analyzes the network formation and dynamical evolution in this model. Section 4 summarizes the main results, followed by theoretical details in Appendix.

## 2. Slime molds network model of swarming self-propelled particles

We recorded the adaptive evolution of a slime molds network in experiments (Fig. 1). Four oat flakes are placed at the vertices of a rectangle and serve as food sources. During the evolution, several characteristic structural changes occur concurrently. First, open-ended veins frequently disappear. Second, when multiple veins connect the same pair of food sources, longer connections are more likely to vanish. Third, curved veins become smoother, leading to a more regular primary vein. Fourth, small loops shrink and vanish. As a result, the four food sources become connected through an approximately rectangular framework (Fig. 1(b)), suggesting an efficient trade-off between transport cost and robustness. To elucidate the formation of optimal Slime molds networks, we develop an agent-based model consisting of $N$ hard-core particles (agents). The *Physarum* plasmodium is coarse-grained into a collection of self-propelled *Physarum* particles. Each particle represents a mesoscopic unit of the organism. Its spatial motion is confined to a two-dimensional plane due to the negligible thickness of the network. Each particle occupies a single spatial unit, and multiple occupancy of the same site is strictly forbidden, reflecting the finite size of particles. The state of particle $\boldsymbol{i}$ is denoted by position $\boldsymbol{r}_i = (x_i, y_i)$ and orientation $\boldsymbol{p}_i(t) = (\cos\theta_i, \sin\theta_i)$, where $\theta_i$ denotes its instantaneous direction of motion. Each particle tends to align its orientation with the direction of local chemoattractant gradient, produced by food sources and other particles.

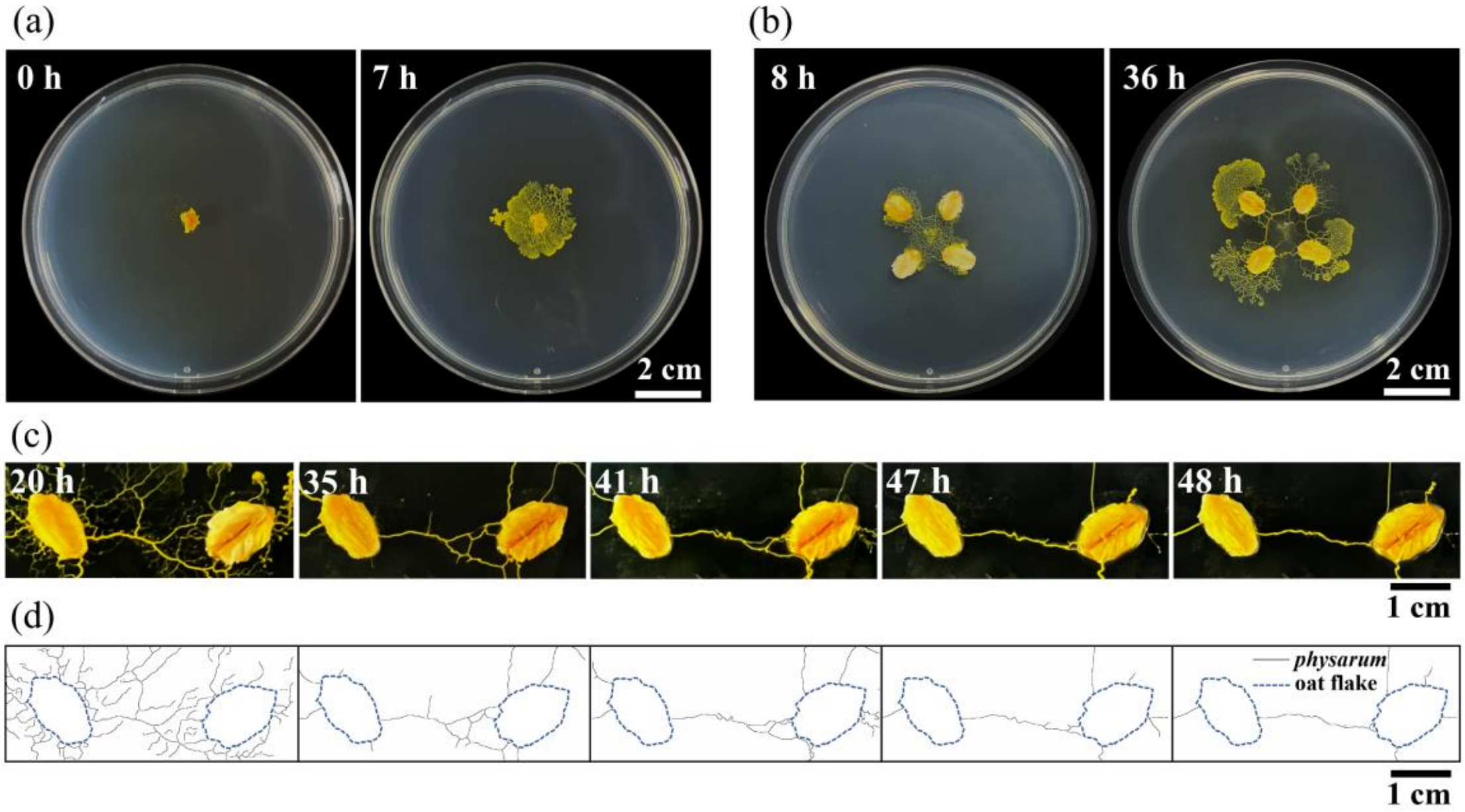

Fig. 1 Reorganization of slime molds network under different nutrient conditions. (a) Homogeneous growth of *Physarum rigidum* in the absence of food sources (0-7 h). The newly inoculated *Physarum rigidum* piece expands radially, forming a dense, disc-shaped network by 7 h. (b) Nutrient-induced adaptation with four food sources (8-36 h). A discoid organism similar to (a) is established by 7 h, prepared separately. Four oat flakes are then introduced as food sources. At 8 h, the network shows initial signs of reorganization in response to nutrient. It condenses into an approximately rectangular frame, with primary veins interconnecting all four food sources by 36 h. (c)Nutrient-induced adaptation with two food sources (20-48 h). (d) Outline of (c). The primary vein exhibits progressive smoothing, while small loops shrink and disappear.

## 2.1. Chemoattractant field generated by food sources and particles

*Physarum* particle behavior, especially its orientation dynamics, is governed by a chemoattractant concentration field $\varphi(r, t)$. Here, chemoattractant does not denote a single identified chemical species; rather, it represents the net attractive effect of chemical cues in the system, obtained by subtracting repulsive contributions such as inhibitors and extracellular slime trails from attractive contributions such as nutrients[40–44]. We assume that physical environmental conditions, including humidity, substrate stiffness, light, and temperature[15,45–48], are spatially uniform. Their possible effects on real *Physarum* behavior are not included in $\varphi$ and lie beyond the scope of this model.

Under this description, $\varphi$ contains two contributions: static food sources and moving particles. Food sources generate large-scale chemical gradients that attract particles globally, whereas particles locally deposit short-lived chemoattractant during motion, thereby reinforcing recently used paths. Through this field, particles interact in a field-mediated manner, as the trail left by one particle modifies the subsequent motion of nearby particles.

In the model, each food source is represented as a finite circular or square region in which $\varphi$ is maintained at a constant value $Q$. Outside source regions, the diffusion of chemoattractant is governed by the diffusion equation,

$$\frac{\partial \varphi}{\partial t} = D_\varphi \left( \frac{\partial^2 \varphi}{\partial x^2} + \frac{\partial^2 \varphi}{\partial y^2} \right), \tag{1}$$

where $D_\varphi$ is the diffusion coefficient of the chemoattractant. The analytical solution for $\varphi$ outside a single circular source is provided in Appendix A. A finite-difference representation of Eq. (1) is given by

$$\begin{aligned} \varphi(x, y, t + \Delta t) = \varphi(x, y, t) + D_\varphi \Delta t &\left[ \frac{\varphi(x + \Delta x, y, t) - 2\varphi(x, y, t) + \varphi(x - \Delta x, y, t)}{(\Delta x)^2} \right. \\ &\left. + \frac{\varphi(x, y + \Delta y, t) - 2\varphi(x, y, t) + \varphi(x, y - \Delta y, t)}{(\Delta y)^2} \right]. \end{aligned} \tag{2}$$

Assuming $\Delta x = \Delta y = h$，and defining $k = \frac{4 D_\varphi \Delta t}{h^2}$, Eq. (2) can be rewritten as

$$\begin{aligned} \varphi(x, y, t + \Delta t) = (1 - k) \cdot \varphi(x, y, t) + \frac{k}{4} [&\varphi(x + h, y, t) + \varphi(x - h, y, t) \\ &+ \varphi(x, y + h, t) + \varphi(x, y - h, t)]. \end{aligned} \tag{3}$$

Thus, the local concentration at the next time step is expressed as a linear combination of the current local concentration and the concentrations at its four nearest neighboring sites.

A particle deposits an amount $q$ of chemoattractant only when it successfully completes a displacement and occupies its new position $\boldsymbol{r}_i(t + \Delta t)$. If its motion is blocked by neighboring particles because of the hard-core exclusion, no chemoattractant is deposited. At the continuum level, the chemoattractant deposited by a moving particle can be described by a convection-diffusion equation with a localized source term,

$$\frac{\partial \varphi}{\partial t} + v_{\mathrm{x}} \frac{\partial \varphi}{\partial x} + v_{\mathrm{y}} \frac{\partial \varphi}{\partial y} = D_\varphi \left( \frac{\partial^2 \varphi}{\partial x^2} + \frac{\partial^2 \varphi}{\partial y^2} \right) + q \delta(x - v_{\mathrm{x}} t) \delta(y - v_{\mathrm{y}} t). \tag{6}$$

where $v_{\mathrm{x}}$ and $v_{\mathrm{y}}$ are the velocity components of the moving particle, and $D_\varphi$ is the diffusion coefficient of the chemoattractant. The diffusion term tends to homogenize the deposited concentration over the plane, whereas advection stretches the concentration profile along the direction of particle motion. The interplay between diffusion and advection therefore produces an elongated chemoattractant trail, which records the recent trajectory of the moving particle and subsequently attracts nearby particles. The balance between diffusion and advection causes $\varphi$ to form a conical chemoattractant trail wake behind the moving particle. This wake records the recent trajectory of the particle and can subsequently guide the motion of nearby particles.

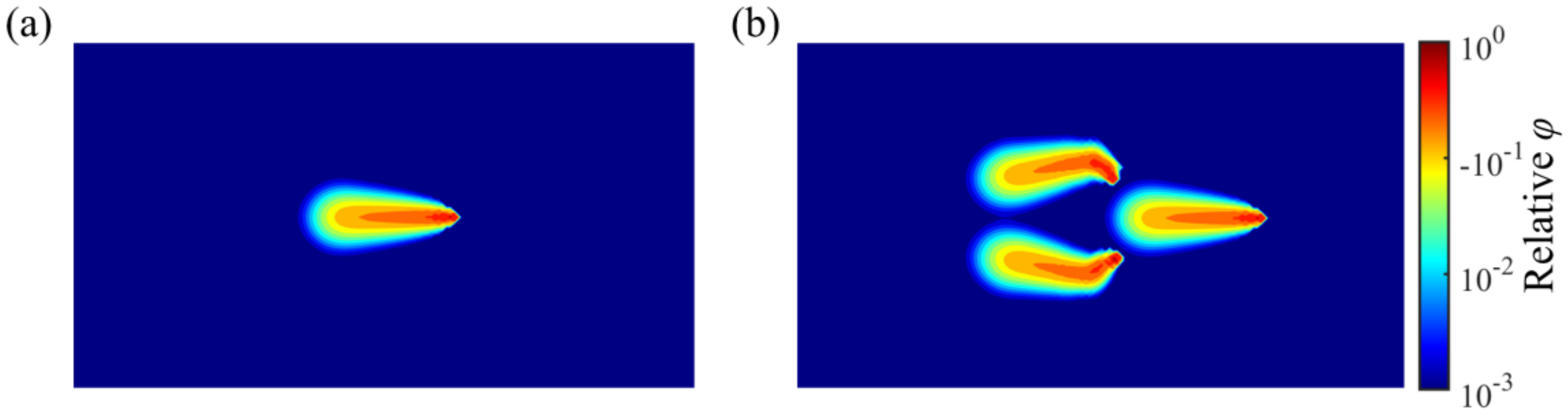

Fig. 2 Chemoattractant wakes generated by moving particles. (a) Conical wake formed behind a particle moving to the right. (b) Chemotactic redirection of neighboring particles. The top and bottom particles initially move rightward and outward, but are redirected inward after sensing the chemoattractant wake generated by the middle particle.

This particle-generated trail should not persist indefinitely. Similar to trail-laying phenomena in marching ants[49], the deposited chemoattractant gradually decays, providing only a temporary memory of past motion. To describe this effect, a linear decay term is added to Eq. (6), yielding

$$\frac{\partial \varphi}{\partial t} + v_x \frac{\partial \varphi}{\partial x} + v_y \frac{\partial \varphi}{\partial y} = D_\varphi \left( \frac{\partial^2 \varphi}{\partial x^2} + \frac{\partial^2 \varphi}{\partial y^2} \right) + q\delta(x - v_x t)\delta(y - v_y t) - \gamma\varphi. \tag{7}$$

where $\gamma$ is the decay rate of the chemoattractant field. A larger $\gamma$ shortens the lifetime of old trails, thereby weakening the memory of past particle motion and accelerating the remodeling of the slime molds network.

## 2.2. Chemotactic dynamics of self-propelled particles with volume exclusion

The motion of each self-propelled particle follows four steps: environment sensing, orientation adjustment, attempted displacement, and chemoattractant deposition after successful displacement, as illustrated in Fig. 3. At each time step, particle $\boldsymbol{i}$ first senses the chemoattractant concentration $\varphi$ at three sensing points relative to its current orientation $\boldsymbol{p}_i$: left, forward, and right These sensing positions are defined as

$$\boldsymbol{r}_i^{\text{lft}} = \boldsymbol{r}_i + d_{\text{sense}}\boldsymbol{n}(\theta_i + \alpha), \tag{8}$$

$$\boldsymbol{r}_i^{\text{fwd}} = \boldsymbol{r}_i + d_{\text{sense}}\boldsymbol{p}_i, \tag{9}$$

$$\boldsymbol{r}_i^{\text{rgt}} = \boldsymbol{r}_i + d_{\text{sense}}\boldsymbol{n}(\theta_i - \alpha). \tag{10}$$

where $d_{\text{sense}}(> 0)$ is the sensing distance, $\alpha(> 0)$ is the angular offset of the lateral sensors, and $\boldsymbol{n}(\theta) = (\cos\theta, \sin\theta)$ denotes the unit vector pointing in direction $\theta$. The particle then compares the chemoattractant concentrations at the three sensing positions, denoted by $\varphi_i^{\text{lft}}$, $\varphi_i^{\text{fwd}}$, and $\varphi_i^{\text{rgt}}$, respectively, as illustrated in Fig. 3(a). Its orientation is adjusted toward the direction with the highest sensed concentration by a fixed turning angle $\beta$ (as shown in Fig. 3(b)), according to

$$\theta_i^{\text{new}} = \begin{cases} \theta_i + \beta, & \text{if } \varphi_i^{\text{lft}} \text{ is the largest} \\ \theta_i, & \text{if } \varphi_i^{\text{fwd}} \text{ is the largest} \\ \theta_i - \beta, & \text{if } \varphi_i^{\text{rgt}} \text{ is the largest} \end{cases}. \tag{11}$$

Thus, if the highest concentration is sensed on the left or right, the particle turns toward that side; if the forward concentration is the highest, it keeps the current orientation.

After the orientation adjustment, the particle attempts to move according to the stochastic equation of motion,

$$\Delta \boldsymbol{r}_i = v_0 \Delta t \boldsymbol{p}_i^{\text{new}} + \sqrt{2D_{\text{p}}\Delta t}\boldsymbol{\eta}_i. \tag{12}$$

Here, $v_0$ is the constant self-propulsion speed, $\Delta t$ is the time step, and $\boldsymbol{p}_i^{\text{new}} = (\cos\theta_i^{\text{new}}, \sin\theta_i^{\text{new}})$ is the post-adjustment orientation vector. The second term represents the stochastic displacement, where $D_{\text{p}}$ is the diffusion coefficient of the particle, and $\boldsymbol{\eta}_i = (\eta_{i,x}, \eta_{i,y})$ is a Gaussian random vector whose two components are independently drawn from the standard normal distribution, $\eta_{i,x}, \eta_{i,y} \sim N(0,1)$. Thus, the target position is given by

$$x_i(t + \Delta t) = x_i(t) + v_0 \cos\theta_i^{\text{new}} \Delta t + \sqrt{2D_{\text{p}}\Delta t}\eta_{i,x}, \tag{13}$$

$$y_i(t + \Delta t) = y_i(t) + v_0 \sin\theta_i^{\text{new}} \Delta t + \sqrt{2D_{\text{p}}\Delta t}\eta_{i,y}. \tag{14}$$

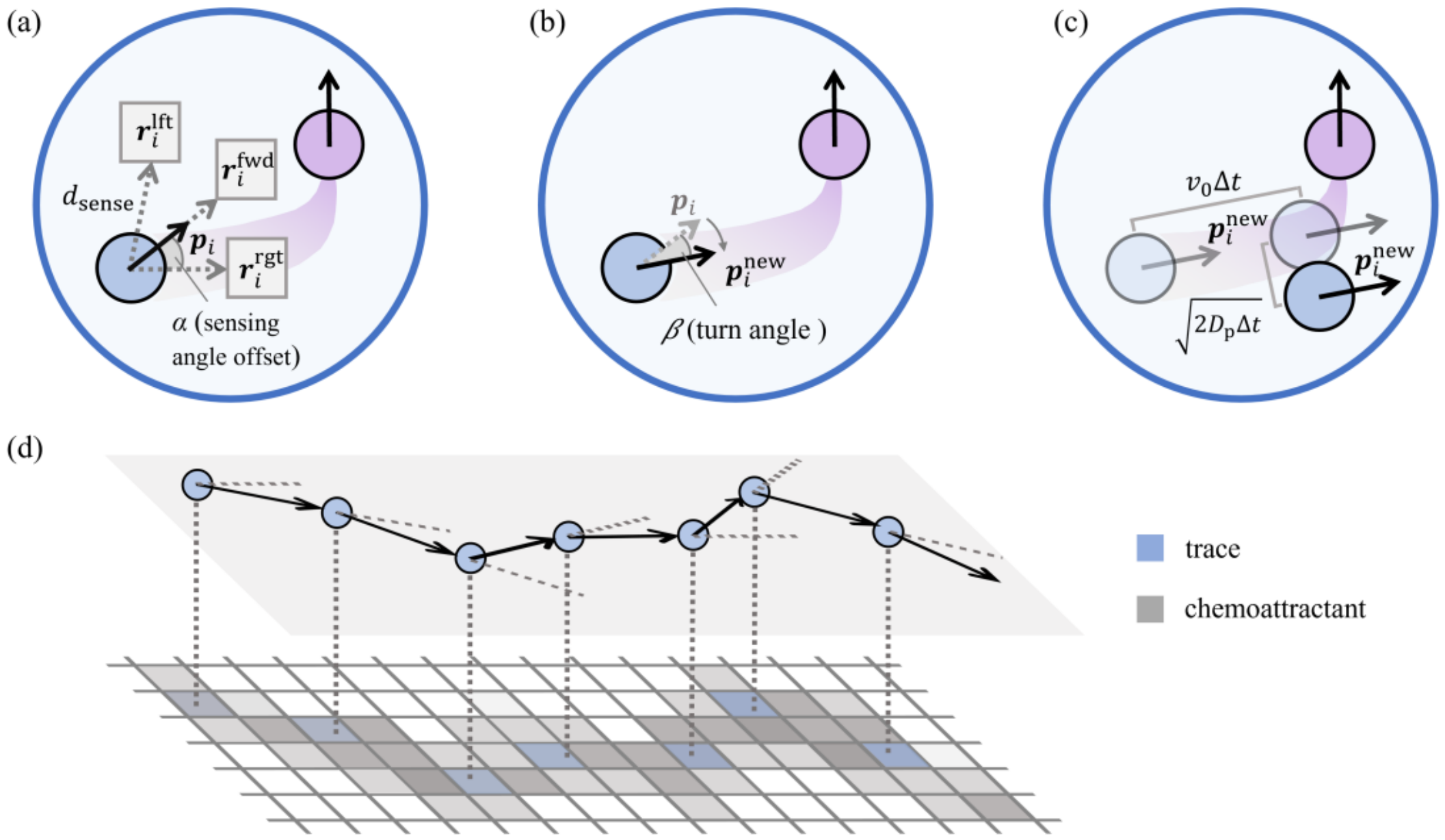

Fig. 3 The self-propelled motion of a *Physarum* particle in a circular domain. (a) Chemoattractant sensing. The blue particle probes $\varphi$ at three positions around it. In this example, $\varphi$ comes from the conical chemoattractant wake of the purple particle. (b) Orientation adjustment. The blue particle turns by $\pm\beta$ if the left/right position has the highest $\varphi$; otherwise keeps its current orientation. (c) Noisy displacement with volume exclusion. The attempted displacement consists of a directed motion along $\boldsymbol{p}_i^{\text{new}}$ and a stochastic motion. If the target position is unoccupied, the blue particle moves successfully and deposits chemoattractant there. (d) Trajectory over successive steps, shown together with the lattice used for occupancy checking.

Because each particle possesses a finite size, two particles are precluded from occupying the same spatial position simultaneously. To enforce this volume-exclusion constraint, we adopt a semi-continuous representation in which particles move in continuous space, while their positions are projected onto a discrete grid solely for occupancy verification. Each grid cell accommodates at most one particle. If the target cell is unoccupied, the particle moves to its target position and deposits an amount $q$ of chemoattractant there. If the target cell is already occupied, the attempted displacement is rejected. The particle remains at its current position, randomly reorients for the next attempt, and deposits zero chemoattractant. As a result, in blocked or inefficient paths, the local chemotactic attraction rapidly decreases by the decay term in Eq. (7). In contrast, accessible and efficient paths are progressively reinforced by repeated successful movements and associated deposition events.

# 3. Results and discussion

## 3.1. Formation and morphological evolution of the simulated slime molds network

We simulate the collective evolution of $N$ particles in a two-dimensional circular domain to study the morphogenesis evolution of slime molds disc into a near-rectangular network, as observed in Fig. 1(a). The system contains four food sources arranged at the vertices of a square, whose figure is given in Fig. A1 of Appendix A. Particles are initialized at random positions within the circular domain, with $\theta \sim \mathrm{U}(0,2\pi)$. The parameters in simulations are listed in Table 1, including the lengths, times, concentrations, and coefficients, which are dimensionless parameters and only represent relative magnitudes.

Table.1 Basic parameters of the slime molds model

| Domain diameter | $\Delta x$ | $\Delta y$ | $\Delta t$ | $v_0$ | $d_{sense}$ | $D_{\mathrm{p}}$ | $k$ | $Q$ | $q$ | $\alpha$ | $\beta$ | $\gamma$ |
| --- | --- | --- | --- | --- | --- | --- | --- | --- | --- | --- | --- | --- |
| 200 | 1 | 1 | 1 | 3 | 9 | 0.01 | 0.3 | 1000 | 5 | $\pi/4$ | $\pi/4$ | 0.1 |

The network morphology is visualized by the historic traces of all moving particles, defined by the superposition of all particle trajectories weighted by their recency. The contribution of each trajectory decreases with time, allowing the trace to represent continuous network evolution while retaining its latest geometric features. As shown in Fig. 4(a), the trace of initially scattered particles exhibits many short vein-like segments at $t = 10$. These segments connect with one another, forming a dense network containing numerous small loops. As particles repeatedly move along these veins, $\varphi$ becomes locally enhanced, and the resulting gradients further guide particle migration. Redundant subbranches gradually merge into other branches, causing small loops to coalesce and progressively simplifying the network architecture. This process is visible in the trace evolution from $t = 40$ to 230. By $t = 390$, the network converges to a near-optimal transport structure, i.e., a near-rectangular loop connecting the four food sources, consistent with experimental observations in Fig. 1(a). This structure reduces transportation cost while retaining loop-based robustness, rather than collapsing into a shorter but vulnerable tree-like network.

The network around food source at the upper-left corner undergoes transient over pruning at $t = 90$, reducing its connections with the sources at the lower-right corner to a weaker state than that at $t = 40$. However, particles rapidly repair this disruption spontaneously. The connection paths emerge again as loosely curved veins by $t = 120$, and are gradually tightened to form shorter path. This recovery demonstrates the strong self-correcting capability of the system.

The instantaneous orientations of particles are shown in Fig. 4(b), with colors encoding particle orientations. Initially, the particle orientations are randomly distributed over all directions, and their distribution is invariant under SO(2) rotations. As veins emerge, this continuous symmetry is broken. Particles increasingly move along established veins, resulting in strongly ordered motion along the final network.

## 3.2. Power-law relaxation of network topology and total length

The network structure is quantified by its topological genus number $g$ and total vein length $L$. Open-ended veins do not contribute to the genus and affect only the total length; as unstable structures, they rapidly disappear during the early stage of network evolution. Each independent loop increases $g$ by one, and $g$ remains invariant under continuous deformation of the network. When multiple veins connect the same pair of food sources, the longer vein is more likely to disappear and leave the shorter one, consistent with the empirical rule reported by Tero et al[26]. Meanwhile, many local loops contract inward and eventually vanish. Both processes eliminate loops and thereby reduce the genus. In contrast, the gradual straightening and smoothing of curved veins leave the genus unchanged but decrease the total length. We measure the evolution of $g$ and $L$ for systems with $N = 1000$ and $N = 3000$ particles, both of which decay rapidly with time, as shown in Fig. 5. As networks converges to a single near-rectangular loop, the genus reaches a steady-state value of $g = 1$. The total network length is calculated by segmenting and skeletonizing trace images.

We first assume that the topological contraction of different local loops is an independent process. Since the network contracts to form single loop in the end, the number of removable loops (i.e., the genus number) during evolution is $g(t) - 1$. Under the independent process assumption, the contraction rate is proportional to the current total number of loops, obeying the differential equation $d[g(t) - 1]/dt = -\lambda[g(t) - 1]$, which predicts an exponential relaxation,

$$g(t) = 1 + (g_0 - 1)e^{-\lambda t}. \tag{15}$$

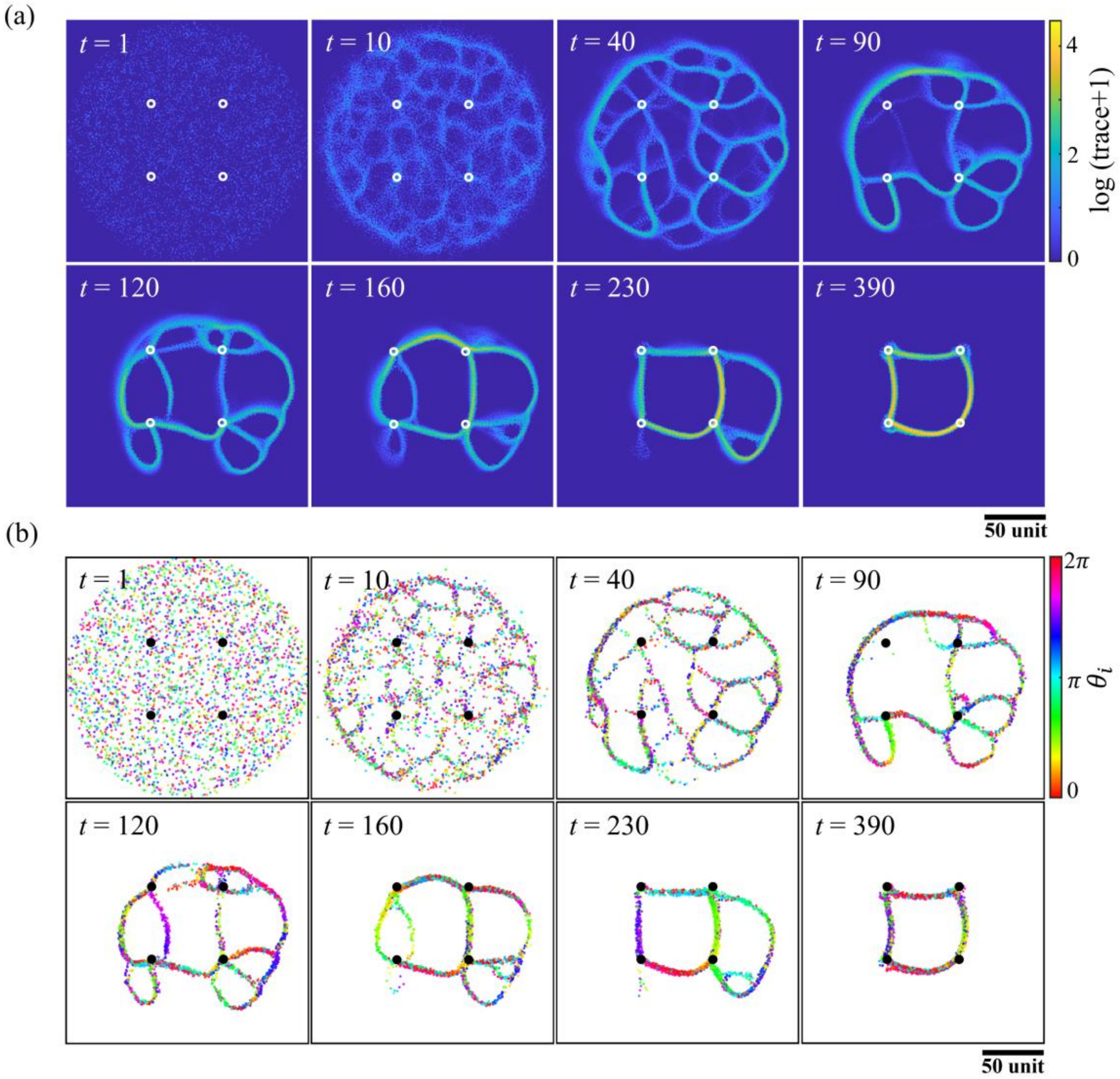

Fig. 4 Simulated evolution of a *Physarum* network with $N = 3000$ particles around four food sources. (a) Trace snapshots at simulation times $t$, showing the evolution of network morphology. Food sources are indicated by white circles. (b) Corresponding particle configurations, with colors encoding particle orientations. Food sources are indicated by black dots.

Here, $g_0$ is the initial genus and $\lambda$ is the decay rate. However, as shown in Fig. 5(a), the simulated genus number relaxation curves for both $N = 1000$ and $N = 3000$ deviate markedly from linearity in the semi-logarithmic plot, particularly for $t > 100$. Therefore, the loop annihilation process is not an independent process, the annihilation of one loop is strongly correlated with the annihilation of another loop. We introduced a nonlinear annihilation equation of excess loops,

$$d[g(t) - 1]/dt = -\lambda[g(t) - 1]^m, \tag{16}$$

where $m$ is the power index of nonlinear coupling. Eq. (16) predicts exponential relaxation for $m = 1$. For $m > 1$, the genus number evolves according to following equation,

$$g(t) - 1 = \{(g_0 - 1)^{1-m} + (m - 1)\lambda t\}^{-\frac{1}{m-1}}. \tag{17}$$

The first term at the right-hand side of Eq. (17) is constant. The time dependent term of Eq. (17) dominates over a long-time evolution, which is proportional to a power of time $t$

$$g(t) - 1 \propto t^{-\frac{1}{m-1}}. \tag{18}$$

Thus, the nonlinear loop-elimination process gives rise to power-law relaxation, which fits well with the simulated data of genus number evolution,

$$g(t) = at^b + 1. \tag{19}$$

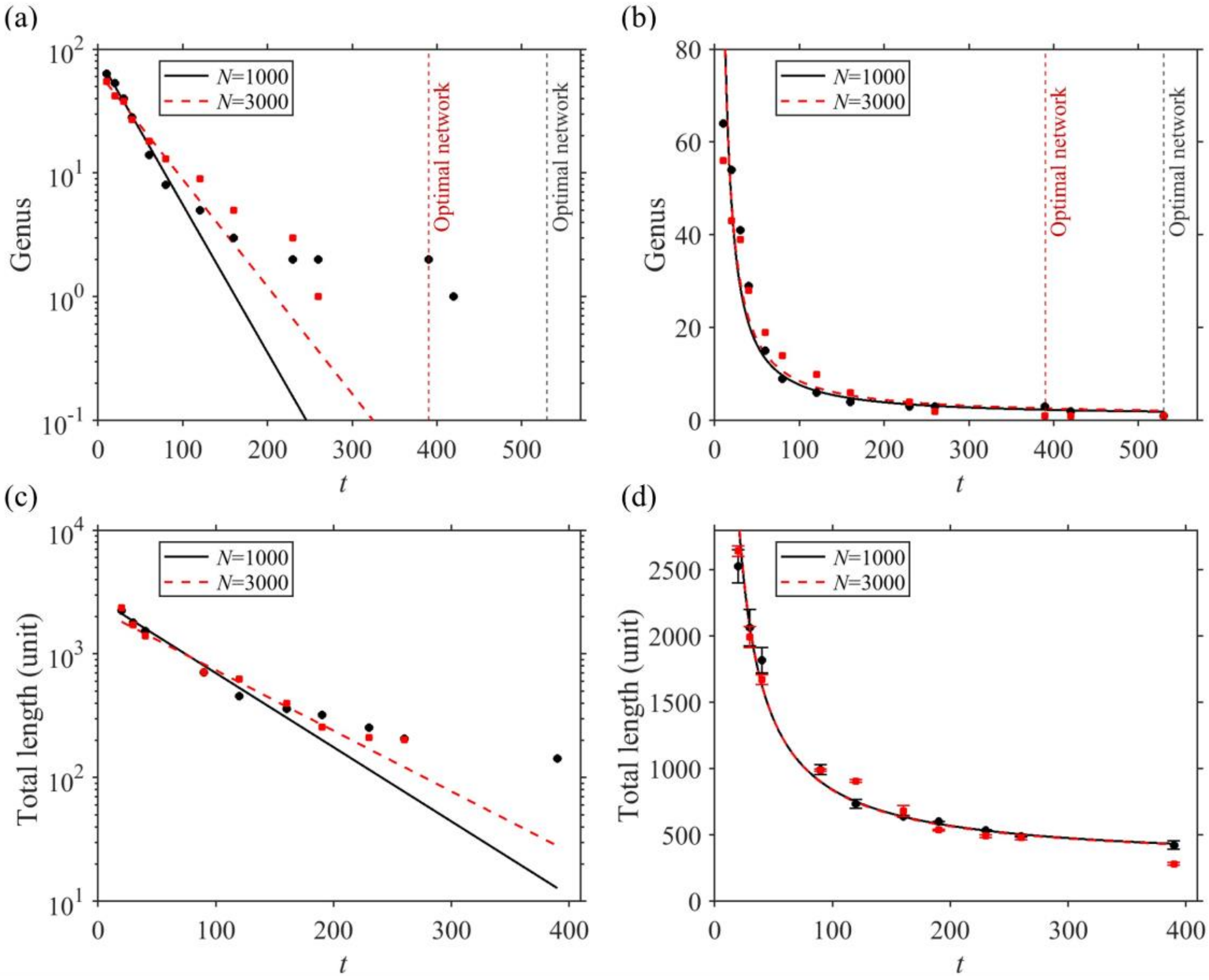

Fig. 5 Decay of network genus and total length for $N = 1000$ and $N = 3000$. Vertical dashed lines indicate the formation of the steady optimal network. (a) Semi-logarithmic plots of genus, with $g_\infty = 1$ subtracted beforehand. Straight lines denote exponential fits. (b) Genus evolution with power-law fits. (c) Semi-logarithmic plots of total length, with $L_\infty = 282$ subtracted beforehand. Straight lines denote exponential fits. (d) Total length evolution with power-law fits.

As shown in Fig. 5(b), the fitting parameters are $a = 1597.75$ and $b = -1.19$ for $N = 1000$, and $a = 1334.85$ and $b = -1.12$ for $N = 3000$. The power index $b$ for $N = 1000$ is approximately equal to that for $N = 3000$, indicating that the loop decay rate has a weak dependence on the total particle number. Analytically matching Eq. (18) with Eq. (19) yields $b = -1/(m-1)$, which further derives $m \approx 1.84$ for $N = 1000$ and $m \approx 1.89$ for $N = 3000$, suggesting a coupling power index close to two. Thus, the annihilation rate of excess loops is approximately proportional to the square of total number of loops, which indicating a coalescence process of the nearest neighboring touching loops, instead of an independent annihilation process of individual loop.

Because the transportation cost is proportional to the total length, its temporal evolution can be characterized by $L(\mathrm{t})$. Similar to the genus number $g$, $L$ deviates markedly from exponential relaxation (Fig. 5(c)) and is also well described by a power law (Fig. 5(d)),

$$L(t) = a' t^{b'} + c', \tag{20}$$

where $c' = 282$ is the asymptotic total length. For $N = 1000$, the fitted parameters are $a' = 48820.95$ and $b' = -0.97$, whereas for $N = 3000$, $a' = 46530.69$ and $b' = -0.96$. Note here the absolute value of the decay power of total length is smaller than 1 (i.e., $0.97<1$), while the decay power of genus number is larger than 1 (i.e., $1.12>1$), indicating that the decay speed of genus number is faster than that of total length. The long-time relaxation behavior of both the total length and the genus number depend weakly on particle number. However, the network with $N = 3000$ reaches the optimal structure in fewer time steps than that with $N = 1000$.

## 3.3. Oscillatory shuttle flow and collective alignment

The initially scattered particles become more concentrated within established veins as the transport network evolves. To characterize the particle motion in the network, three rectangular sampling regions, labeled by A, B, and C, are selected around representative veins, as shown in Fig. 6(a). Particle velocities within these veins exhibit spontaneous back-and-forth oscillations. In region A, most particles move in the direction $\theta = \pi$ at $t = 250$, whereas many reverse their motion toward $\theta = 0$ at $t = 300$. Comparable directional reversals occur in all three regions from $\mathrm{t} = 200$ to 250 and again from $\mathrm{t} = 250$ to 300, as reflected by changes in the dominant color and the admixture of contrasting colors in Fig. 6(b). These periodic reversals indicate the spontaneous emergence of oscillatory shuttle flow from the collective motion of self-propelled particles. This behavior is qualitatively consistent with the oscillatory cytoplasmic flow observed in living *Physarum*, which plays an important role in coordinating growth and intracellular resource transport[24].

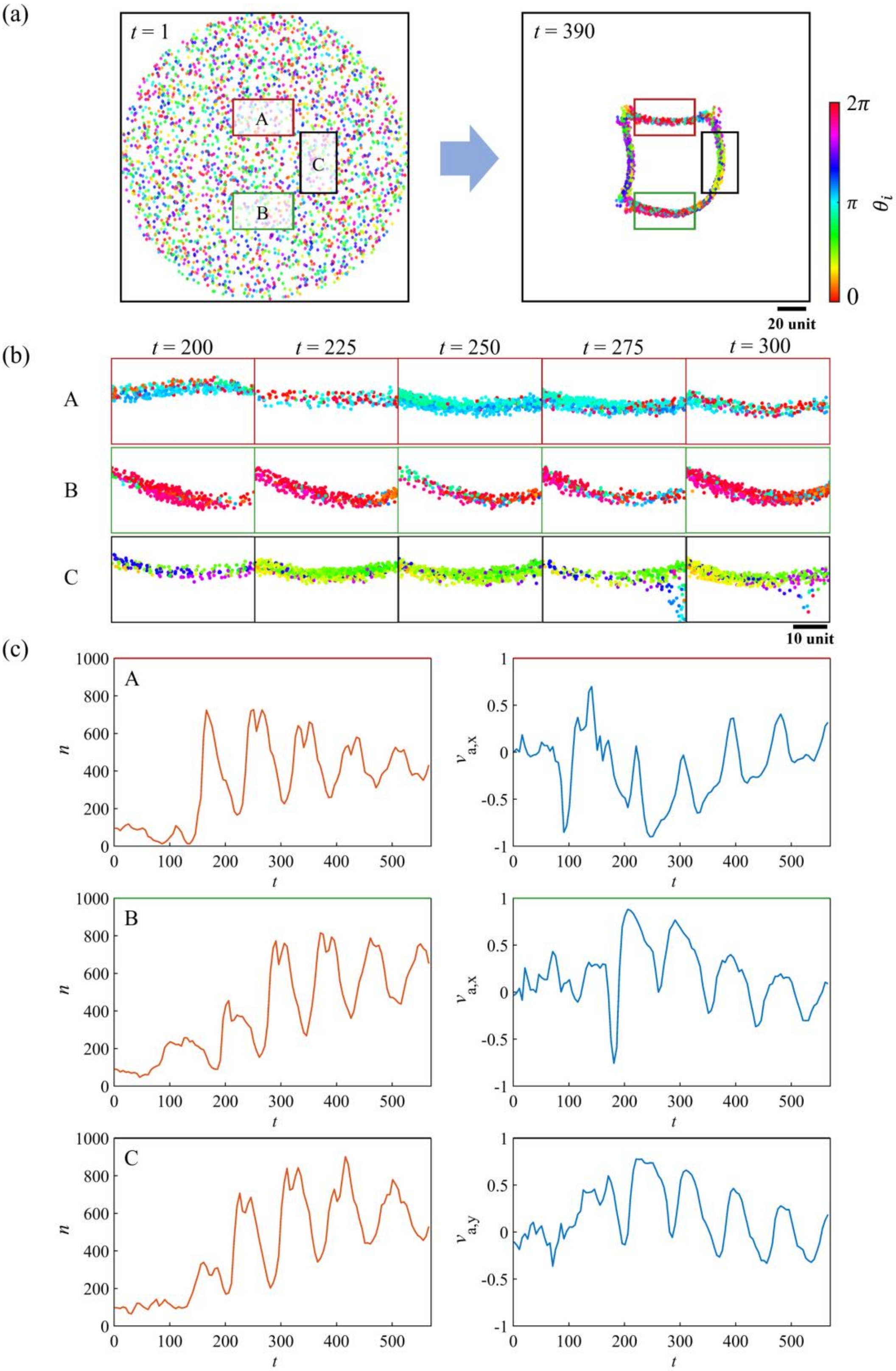

Fig. 6 Oscillatory particle motion in the network for $N = 3000$. (a) Particle configurations at $t = 0$ and $t = 390$. Rectangles A, B, and C indicate the sampling regions. (b) Particle configurations in regions A, B, and C at selected times, with colors encoding particle orientations. Region C is rotated by 90° for visual comparison. (c) Temporal oscillations of the particle population and dominant component of the order parameter in each region.

The emergent shuttle flow produces periodic oscillations in both the particle populations and the mean velocities within each vein. Because the total particle number $N_{\mathrm{total}}$ is conserved, the population in the fourth vein is determined by $N_4(t) = N_{\mathrm{total}} - N_{\mathrm{A}}(t) - N_{\mathrm{B}}(t) - N_{\mathrm{C}}(t)$. Figure 6(c) shows that the particle populations in regions A, B, and C oscillate with a period of approximately $T = 95$. Their maxima and minima occur at different times, indicating that the oscillations in different veins are out of phase. This phase difference reflects the conservation of the total particle number and the coordinated redistribution of particles among the veins.

In analogy with the scalar order parameter in the Vicsek model[50], we define a vectorial order parameter to retain directional information,

$$\boldsymbol{v}_{\mathrm{a}} = \frac{1}{N_{\mathrm{local}} v_0} \sum_{i=1}^{N_{\mathrm{local}}} \boldsymbol{v}_i. \tag{21}$$

Here, $N_{\mathrm{local}}$ is the number of particles located in the selected region (A, B or C) at a given time. Because particles continuously enter and leave the region, the particles included in the summation vary with time. In two dimensions, the order parameter has two components, $\boldsymbol{v}_{\mathrm{a}} = (v_{\mathrm{a,x}}, v_{\mathrm{a,y}})$. Fig. 6(c) shows the dominant component of $\boldsymbol{v}_{\mathrm{a}}$ in each sampling region: $v_{\mathrm{a,x}}$ for regions A and B and $v_{\mathrm{a,y}}$ for region C. These components oscillate with approximately the same period as the corresponding particle populations. In analogy with ferromagnetic ordering, $|\boldsymbol{v}_{\mathrm{a}}| = 1$ represents complete alignment of all particles, whereas $|\boldsymbol{v}_{\mathrm{a}}| \approx 0$ corresponds to randomly distributed orientations, which is similar to paramagnetic phase in many spin system. Changes in the sign of the dominant components indicate periodic reversals of the shuttle flow, while variations in their magnitudes reflect changes in the degree of local alignment. These oscillations are also visible in Fig. 6(b) through changes in the dominant colors and the intermittent mixing of contrasting colors.

The particle population and order parameter within each region oscillate nearly synchronously, indicating a strong correlation between local density and collective alignment. This correlation arises from the combined effects of volume exclusion and geometric confinement. As more particles enter a vein, the available free space decreases, suppressing transverse motion and channeling successful displacements along the vein. The particle motion therefore becomes more strongly aligned at higher local densities.

# 4. Conclusion

We developed an agent-based model of Slime molds network formation by coarse-graining the plasmodium into a collection of interacting self-propelled particles. Their motion is governed by chemotactic sensing, volume exclusion, and chemoattractant deposition. Static food sources provide long-range guidance, while particle-deposited chemoattractant mediates local interactions and reinforces frequently used paths. Through these simple rules, initially dispersed particles self-organize into a transport network connecting multiple food sources. The network progressively eliminates redundant paths and approaches a near-optimal transport configuration while preserving loop-based robustness. Its genus number and total length exhibit power-law relaxation toward steady values. The model also generates shuttle flow and collective alignment within primary veins, qualitatively reproducing characteristic transport dynamics observed in living slime molds.

These results show how network optimization, collective alignment, and oscillatory transport can emerge from local particle interactions without centralized control. The framework provides a physically realizable basis for reproducing slime molds network formation with interacting active particles and may inform the decentralized design of artificial microswarms and robotic collectives.

# Appendix

## Appendix A. food-source configuration and radial chemoattractant field

We primarily consider a system with four food sources located at the vertices of a square, as shown in Fig. A1. Each food source is represented by a finite region in which the chemoattractant concentration $\varphi$ is maintained at a constant value $Q$.

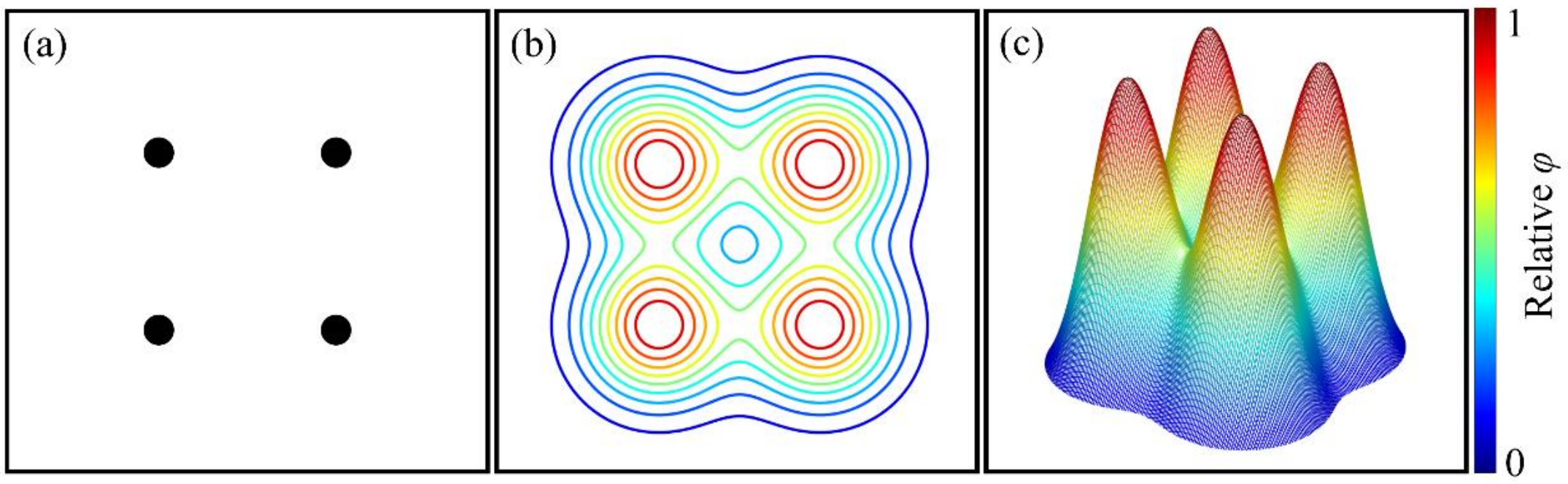

Fig. A1 Configuration of static food sources and the resulting chemoattractant field. Colors represent the relative concentration $\varphi$. (a) Four food sources, indicated by black dots, arranged at the vertices of a square. (b) Contour plot of the chemoattractant concentration at $t = 200$. (c) Surface plot of the concentration field shown in (b).

The setup of finite-sized sources is particularly important in two dimensions. The fundamental solution of the two-dimensional Laplace equation is proportional to $\ln r$, which diverges both as $r \to 0$ and $r \to \infty$. Consequently, prescribing a finite concentration at an isolated point does not provide a regular finite-sized source boundary. A point source of prescribed strength is mathematically possible, but its steady concentration depends logarithmically on an outer length scale, so that an absolute concentration level cannot be specified without an additional far-field condition. We therefore represent each static food source as a finite region with prescribed concentration, which removes the source singularity.

To illustrate the field generated by an individual food source, we consider an idealized circular source of radius a, concentric with a circular domain of radius $R$. Assuming radial symmetry, the chemoattractant concentration outside the source obeys

$$\frac{\partial \varphi}{\partial t} = D_\varphi \left( \frac{1}{r} \frac{\partial}{\partial r} \left( r \frac{\partial \varphi}{\partial r} \right) \right), a < r < R, \tag{A1}$$

with boundary conditions

$$\varphi(a, t) = Q, \varphi(R, t) = 0. \tag{A2}$$

The solution is written as

$$\varphi(r, t) = \varphi_{\text{steady}}(r) + u(r, t), \tag{A3}$$

where the steady-state solution satisfies

$$\frac{1}{r}\frac{d}{dr}\left(r\frac{d\varphi_{\text{steady}}}{dr}\right) = 0, \tag{A4}$$

yielding

$$\varphi_{\text{steady}}(r) = Q\frac{\ln(R/r)}{\ln(R/a)}. \tag{A5}$$

The transient component $u(r,t)$ satisfies homogeneous boundary conditions and can be obtained via separation of variables, as

$$u(r,t) = \sum_{n=1}^{\infty} A_n\psi_n(r)e^{-D_\varphi\lambda_n^2 t}. \tag{A6}$$

where the radial eigenfunctions are

$$\psi_n(r) = J_0(\lambda_n r)Y_0(\lambda_n a) - Y_0(\lambda_n r)J_0(\lambda_n a). \tag{A7}$$

Here, $J_0$ and $Y_0$ are Bessel functions of the first and second kinds, respectively. The eigenvalues $\lambda_n$ are determined by enforcing the boundary condition:

$$J_0(\lambda_n R)Y_0(\lambda_n a) - Y_0(\lambda_n R)J_0(\lambda_n a) = 0. \tag{A8}$$

This condition ensures that the eigenfunctions vanish at both $r = a$ and $r = R$. The coefficients $A_n$ are obtained by projecting the initial condition onto the eigenfunctions,

$$A_n = \frac{\int_a^R r u(r,0)R_n(r)dr}{\int_a^R r R_n(r)^2 dr}. \tag{A9}$$

The transient terms decay with time, and the concentration field consequently approaches the logarithmic steady-state profile in Eq. (A5).